# Polarization-Controlled Interface Registry in Sliding Ferroelectric Tunnel Junctions

Omar Taha[1], Kai Huang[1], and Evgeny Y. Tsymbal[1]*

[1] *Department of Physics and Astronomy & Nebraska Center for Materials and Nanoscience, University of Nebraska, Lincoln, Nebraska 68588-0299, USA*

**ABSTRACT:** Tunneling electroresistance (TER) in ferroelectric tunnel junctions (FTJs) conventionally relies on pre-existing asymmetry between electrodes and/or interfaces. Here, we demonstrate that polarization reversal in sliding FTJs can itself generate the required structural asymmetry. First-principles calculations of interfacial energetics in graphite/polar bilayer *h*-BN/graphite FTJs show that the lowest-energy polarization-reversed state changes one interface from an N-centered to a B-centered registry while preserving the N-centered registry at the other interface. Quantum-transport calculations show that this change in interface registry yields zero-bias TER exceeding 3,000% when the graphite electrodes are undoped or equally doped with electrons or holes. Unequal electrode doping enhances TER to approximately 12,000% near the charge-compensation point of one electrode due to asymmetric screening of polarization charge and changes in the character of tunneling states. These results establish polarization-controlled interface registry as an important structural mechanism for TER in sliding FTJs.

**Email:** tsymbal@unl.edu

## INTRODUCTION

Ferroelectric tunnel junctions (FTJs) provide a means of controlling quantum transport through electrically switchable polarization [1,2]. An ultrathin ferroelectric barrier layer separates two conducting electrodes, and polarization reversal changes the tunneling conductance through the tunneling electroresistance (TER) effect [3,4]. This combination of nonvolatile electrical writing and resistive readout has motivated applications of FTJs in memory and neuromorphic devices [5-8]. Beyond these applications, FTJs provide a platform for exploring electron tunneling through electrostatic barriers and interfacial electronic states controlled by ferroelectric polarization [9–14].

A fundamental requirement for TER is that opposite polarization states have inequivalent transmission properties. If the two states are related by spatial inversion or reflection through the barrier midplane, polarization reversal exchanges the electrodes and maps left-to-right transmission in one state onto right-to-left transmission in the other. Together with time-reversal symmetry in a nonmagnetic junction, this mapping ensures equal total linear-response conductance, and TER vanishes. Conventionally, the required asymmetry is introduced through different electrodes or inequivalent electrode-barrier interfaces. Different electrode screening lengths produce an asymmetric electrostatic potential, causing polarization reversal to change the average tunneling barrier [3]. Ferroelectric displacements can also change interfacial bonding and electronic structure, producing different transmission probabilities for opposite polarizations when the interfaces are inequivalent [15]. In both cases, a pre-existing junction asymmetry converts polarization reversal into a resistance change.

Two-dimensional van der Waals (vdW) heterostructures offer additional freedom to engineer these effects through the choice and stacking of atomically thin constituents [16,17]. Their dangling-bond-free surfaces allow dissimilar electrodes and ferroelectric barriers to be assembled without conventional lattice-matching constraints. Ferroelectric and multiferroic tunnel junctions incorporating layered barriers have demonstrated how electrode selection and interface design can tailor band alignment, polarization screening, and tunneling transmission [18–23].

Beyond this flexibility in material selection, the relative stacking of adjacent layers can itself generate ferroelectricity. In sliding ferroelectrics, nonpolar monolayers acquire an out-of-plane polarization through inversion-symmetry-breaking stacking, and relative lateral translation reverses its direction [24-26]. Experiments established room-temperature switchable polarization in parallel-stacked hexagonal boron nitride (*h*-BN) [27,28], followed by demonstrations of ultrafast memory operation and fatigue-resistant switching [29,30]. Theoretical predictions of large TER in sliding *h*-BN FTJs and multiferroic junctions [31,32], together with experimental observations of multistate tunneling in trilayer BN [33], gate-tunable TER in graphene/h-BN/graphene junctions [34], and large TER in sliding $MoS_2$ junctions [35], establish the relevance of this mechanism to tunneling devices.

These advances motivate an interesting question: can the interlayer sliding that reverses polarization itself generate the interface asymmetry required for TER? This possibility is particularly relevant to junctions with identical electrodes and initially equivalent interfaces. **Figure 1a** illustrates a polar bilayer whose two electrode-barrier interfaces occupy equivalent, energetically favorable registries. Polarization reversal requires relative lateral sliding of the two ferroelectric layers. With the electrodes fixed, this displacement changes at least one interface registry, making the interfaces inequivalent (**Fig. 1b**). Preserving both initial registries would require the adjacent electrode to slide together with the displaced ferroelectric layer (**Fig. 1c**), which is unlikely in a device with mechanically constrained electrodes. The reversed structure obtained through sliding confined to the barrier therefore need not be the mirror- related counterpart of the initial junction. Polarization reversal can thus create structural asymmetry that enables a resistance contrast, without different electrode materials or an initially imposed interface asymmetry.

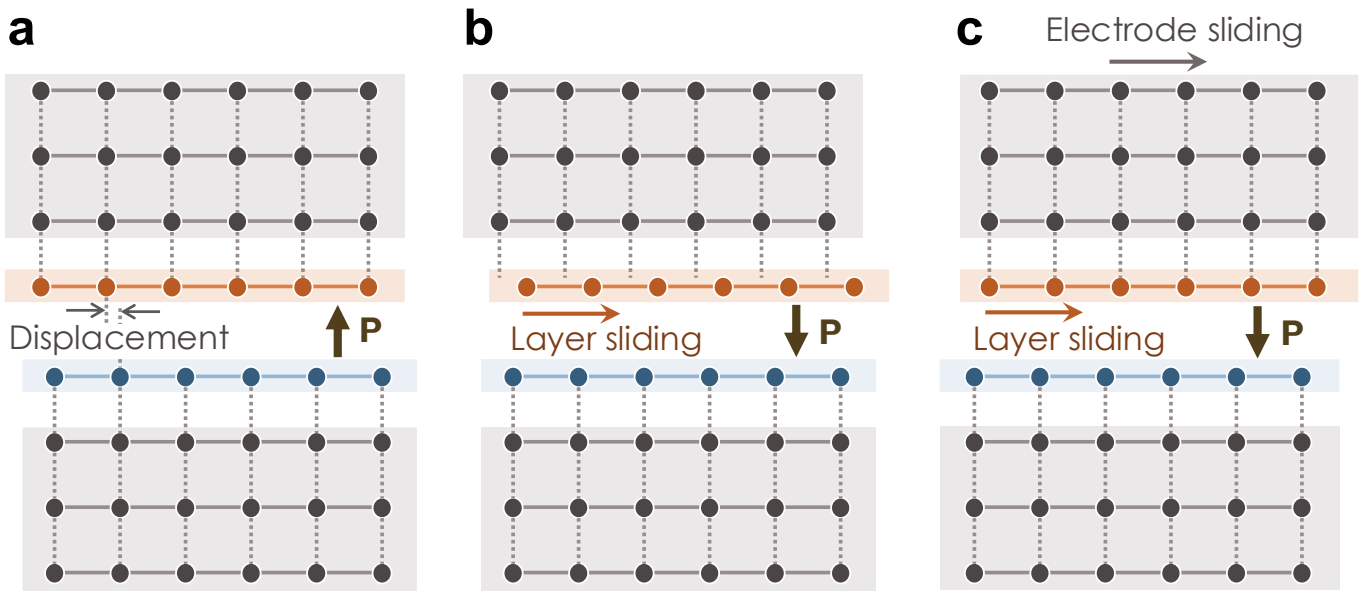

**Fig. 1 | Interface-registry changes upon polarization reversal in a sliding ferroelectric tunnel junction. a,** Initial polar bilayer (orange and blue) between identical electrodes (gray), with equivalent interface registries. **b,** Reversed polarization **P** through layer sliding with fixed electrodes and changed interface registry. **c,** Reversed polarization **P** with preserved interface registry by accompanying electrode sliding, unlikely in a mechanically constrained device. Dashed lines indicate atomic alignment.

In this letter, we demonstrate this mechanism using first-principles electronic-structure and quantum-transport calculations for graphite/polar *h*-BN/graphite FTJs. Starting from an AB-polarized junction with equivalent N-centered interfaces, we determine the preferred interfacial registries for the opposite BA polarization with the graphite electrodes fixed. The minimum-energy BA structure contains inequivalent B- and N-centered interfaces and exhibits finite TER even for equally doped electrodes. Comparison with an idealized polarization-reversed structure that preserves equivalent interface registries distinguishes this structural contribution from asymmetric polarization charge screening induced by unequal electrode doping. While the screening-driven contribution reverses sign between electron and hole doping of one electrode, the registry-induced contribution is positive in both cases. These results identify polarization-controlled interface registry as an important mechanism of TER in sliding FTJs.

## RESULTS

### Material Properties

We first characterize graphite and the polar *h*-BN bilayer using density functional theory (DFT), as described in **Methods**. The relaxed lattice parameters of graphite are $a_{Gr} = 2.51$ Å and $c_{Gr} = 6.63$ Å. Its low-energy electronic structure is dominated by $\pi$ bands derived from C $p_z$ orbitals. **Figure 2a** shows their dispersion along K–H, the direction relevant to transport perpendicular to the layers, with short extensions toward Γ and A. The four $p_z$ orbitals in the primitive cell produce two singlet bands, $A_1$ and $A_2$, and a symmetry-protected doubly degenerate band, E. At the K point ($k_z = 0$), coupling between vertically aligned carbon sites produces the bonding-antibonding splitting of $A_1$ and $A_2$, whereas carbon sites above hexagon centers contribute the E doublet near the Fermi energy ($E_F$). The interlayer-induced splitting between the $A_1$ and $A_2$ bands decreases along K–H, and vanishes at H ($k_z = \pi/c_{Gr}$), where the bands exhibit a graphene-like Dirac crossing.

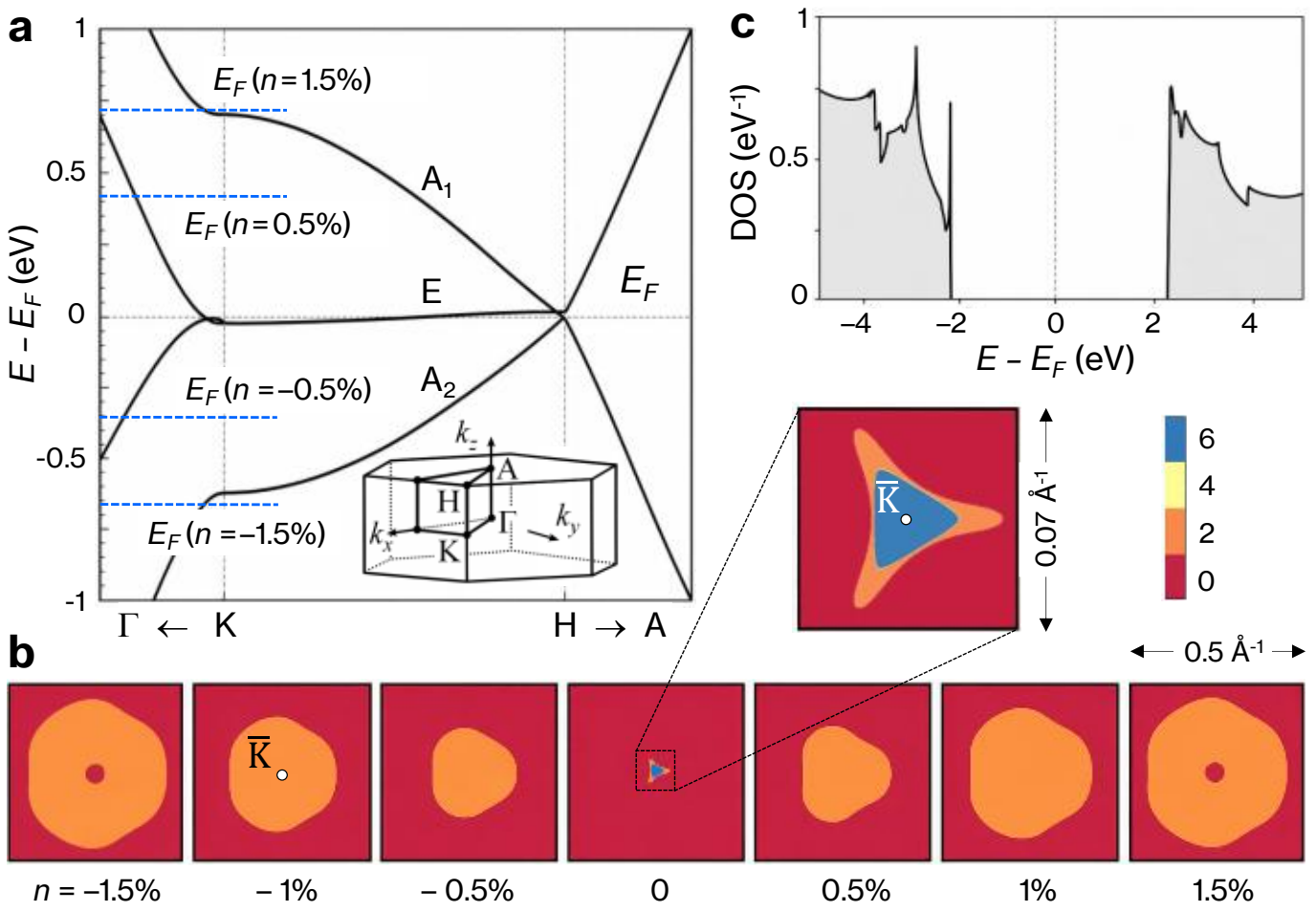

**Fig. 2 | Electronic structure and conduction channels. a,** Graphite band structure along the K–H transport direction, with band symmetries indicated, extended toward Γ and A along K–Γ and H–A, respectively. Blue dashed lines indicate the Fermi energies $E_F$ for the labeled doping concentrations $n = \pm 0.5\%$ and $\pm 1.5\%$. The black dashed line marks the undoped Fermi energy, set to $E_F = 0$. The inset shows the Brillouin zone and selected paths. **b,** Number of conduction channels in bulk graphite in the (001) plane within $\boldsymbol{k}_{\parallel} = \overline{\mathrm{K}} + (\pm 0.25, \pm 0.25)$ $Å^{-1}$ for indicated doping concentrations $n$, with $n > 0$ for electrons and $n < 0$ for holes. The enlarged map shows the undoped case within $\boldsymbol{k}_{\parallel} = \overline{\mathrm{K}} + (\pm 0.035, \pm 0.035)$ $Å^{-1}$. **c,** Density of states (DOS) of a polar-stacked BN bilayer, with the Fermi energy set at midgap.

Electron and hole doping shift $E_F$ upward and downward, respectively, relative to its undoped value (**Fig. S1**). The shift is nonlinear and most pronounced near charge neutrality, with representative Fermi-energy positions for $n = \pm 0.5\%$ and $\pm 1.5\%$ indicated in **Fig. 2a**. These shifts modify the graphite states available for tunneling and their energy alignment with the *h*-BN barrier.

**Figure 2b** shows the number of propagating channels along the [001] direction at $E_F$ as a function of transverse wave vector $\boldsymbol{k}_{\parallel}$ and electrode doping $n$. At charge neutrality, these channels occupy a small pocket around the projected K point, $\overline{\mathrm{K}}$, resolved in the enlarged map. The central region supports six channels, including spin degeneracy, contributed by the $A_1$ singlet and E doublet. Electron (hole) doping expands the $A_1$ ($A_2$) pocket and removes the E pocket as $E_F$ shifts beyond its energy range, producing predominantly two-channel regions around $\overline{\mathrm{K}}$. At larger $|n|$, the projected Fermi surface becomes annular, enclosing a central region without propagating states. In this region, no real $k_z$ solution exists at $E_F$, and the corresponding states are evanescent along the transport direction. This transition occurs near $n \approx +1.4\%$ and $-1.34\%$, corresponding to $E_F$ shifts of approximately +0.71 eV and –0.62 eV, respectively, matching the energies of the $A_1$ and $A_2$ bands at K (**Fig. 2a**). Here, positive and negative $n$ denote electron and hole doping, respectively.

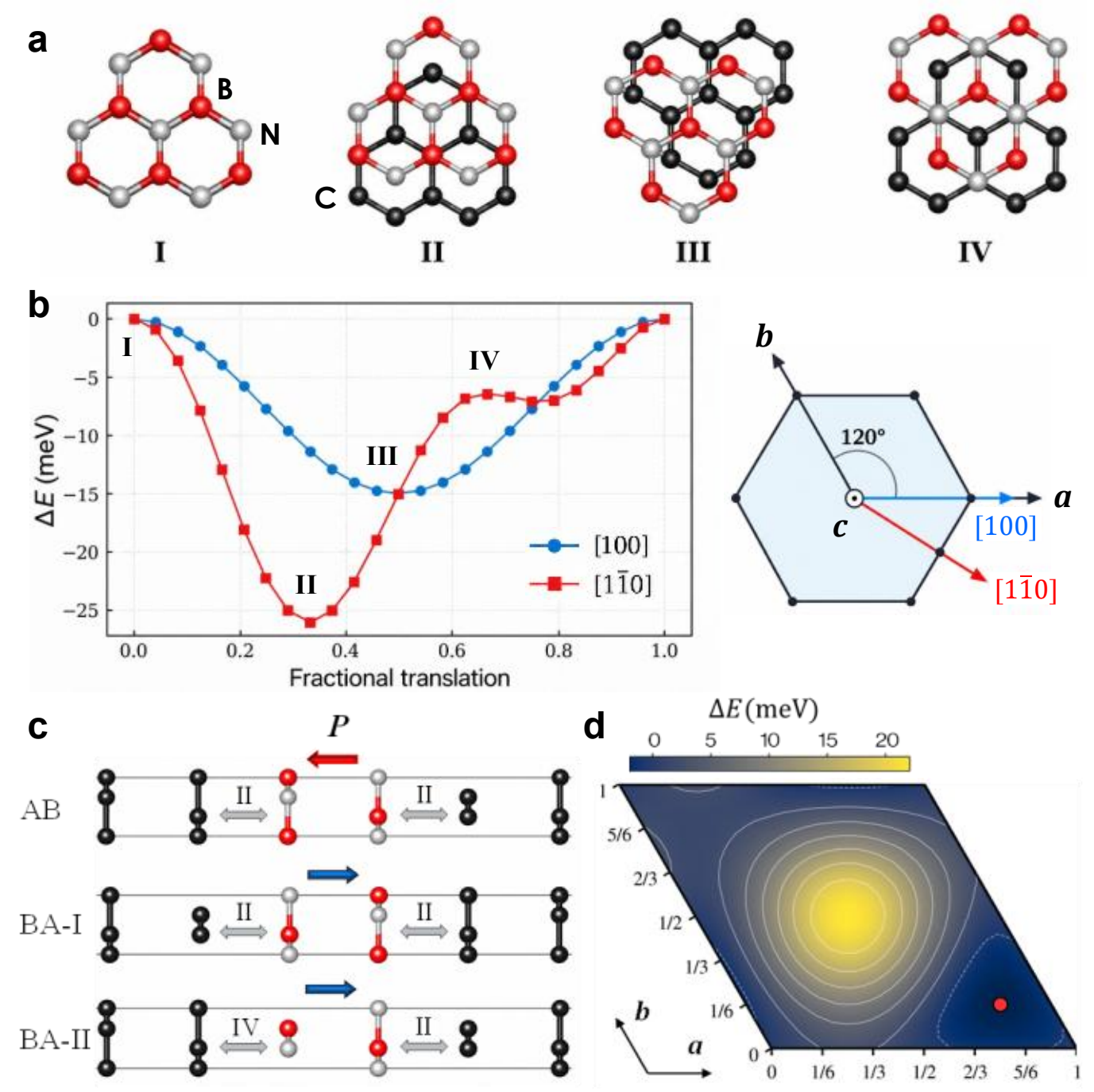

**Fig. 3 | Stacking configurations and energetics of graphite/*h*-BN interfaces and FTJs. a,** Representative graphite/*h*-BN stacking configurations (I–IV). Configuration I corresponds to AA stacking, with B and N atoms directly above C atoms. **b,** Relative energy of an *h*-BN monolayer sliding on graphite along the $[100]$ and $[1\bar{1}0]$ directions, shown on the right. Labels I–IV identify the configurations in **a**. **c,** Atomic structures of the initial AB state, the idealized mirror-symmetric BA state (BA-I), and the relaxed state reached by sliding (BA-II). Polarization **P** and interfacial registries are indicated. **d,** Stacking-energy landscape used to identify the preferred BA-II configuration marked by red dot.

Hexagonal boron nitride (*h*-BN) is a wide-bandgap insulator [36-38]. Although an isolated monolayer is nonpolar, bilayers with the same in-plane crystallographic orientation support opposite out-of-plane polarizations in the AB and BA registries [24-26]. These registries are related by one-third of an in-plane lattice translation along the $[1\bar{1}0]$ direction. Our DFT calculations yield relaxed bilayer lattice parameter $a_{BN} = 2.47$ Å ($c_{BN} = 6.71$ Å), corresponding to a lattice mismatch of 1.6% relative to graphite. The bilayer density of states (DOS) exhibits a bandgap of 4.5 eV (**Fig. 2c**), consistent with the previous calculations [39]. Berry-phase calculations give an out-of-plane polarization of 0.68 $\mu C/cm^2$ (**Fig. S2**) in good agreement with experiment [27].

## Interface Energetics and FTJ Structure

To establish a realistic interface geometry, we calculate the stacking energy of an *h*-BN monolayer on graphite with the in-plane lattice parameter $a$ fixed to that of graphene, $a_{Gr} = 2.51$ Å. Starting from the AA configuration (I), in which B and N atoms lie directly above C atoms (**Fig. 3a**, left), we slide the monolayer along the $[100]$ and $[1\bar{1}0]$ directions (**Fig. 3b**). The energy minimum occurs at configuration II, with N atoms above the centers of carbon hexagons, in agreement with previous work [40]. We adopt this preferred registry at both interfaces to construct a graphite/*h*-BN/graphite FTJ containing an AB-stacked *h*-BN bilayer. This structure represents the initial, “as-grown” junction before polarization reversal.

Next, we determine the preferred junction structure for the opposite polarization, corresponding to BA stacking of the *h*-BN bilayer. Relative to the initial AB state (**Fig. 3c**, top), BA stacking requires a relative displacement of the two layers by one-third of an in-plane lattice vector along $[1\bar{1}0]$. Keeping the graphite electrodes fixed, we translate the BA-stacked bilayer as a whole across the in-plane unit cell to minimize the combined energy of the two interfaces. The resulting energy landscape (**Fig. 3d**) identifies BA-II as the preferred configuration (**Fig. 3c**, bottom). In this configuration, one *h*-BN layer retains the favorable interface-II registry, while the other is displaced by the full one-third lattice vector and adopts registry IV. The junction thus has inequivalent N-centered (II) and B-centered (IV) interfaces. This structure realizes the mechanism illustrated in **Fig. 1b**: polarization reversal through interlayer sliding changes one interface registry, generating interface asymmetry in a junction with identical electrodes and initially equivalent interfaces.

For comparison, we construct the idealized mirror-related BA-I configuration (**Fig. 3c**, middle), which preserves registry II at both interfaces. This structure cannot be obtained from AB by sliding only the *h*-BN layers while keeping the electrodes fixed. Preserving both interfacial registries also requires lateral displacement of the graphite electrodes. Although unrealistic in a mechanically constrained device, BA-I thus serves as a reference for isolating the effect of interface registry: both BA-I and BA-II have the same *h*-BN bilayer polarization, but only BA-II has inequivalent interfacial registries.

Using the preferred interfacial registry, we construct a graphite/*h*-BN/graphite FTJ containing an AB-stacked *h*-BN bilayer and six graphene layers on each side, connected to semi-infinite graphite electrodes (**Fig. S3a**). The layer-resolved DOS places the Fermi energy, $E_F$, within the *h*-BN band gap approximately 1.3 eV above the *h*-BN valence-band maximum (VBM) and shows that the outer graphene layers recover the bulk-like electronic structure of graphite (**Fig. S3b**). Equal electron (hole) doping of both electrodes at $n$ = +0.5% (−0.5%) shifts $E_F$ in graphite by approximately +0.42 eV (−0.35 eV) relative to its undoped value (**Figs. S3c,d** and **Fig. 2a**, blue horizontal lines). The corresponding offset between $E_F$ and the *h*-BN VBM, $E_F - E_{VBM}$, is approximately 1.7 eV (0.9 eV) (**Figs. S3c,d**). Electrode doping thus changes both the available propagating states in graphite and the band alignment with the ferroelectric barrier.

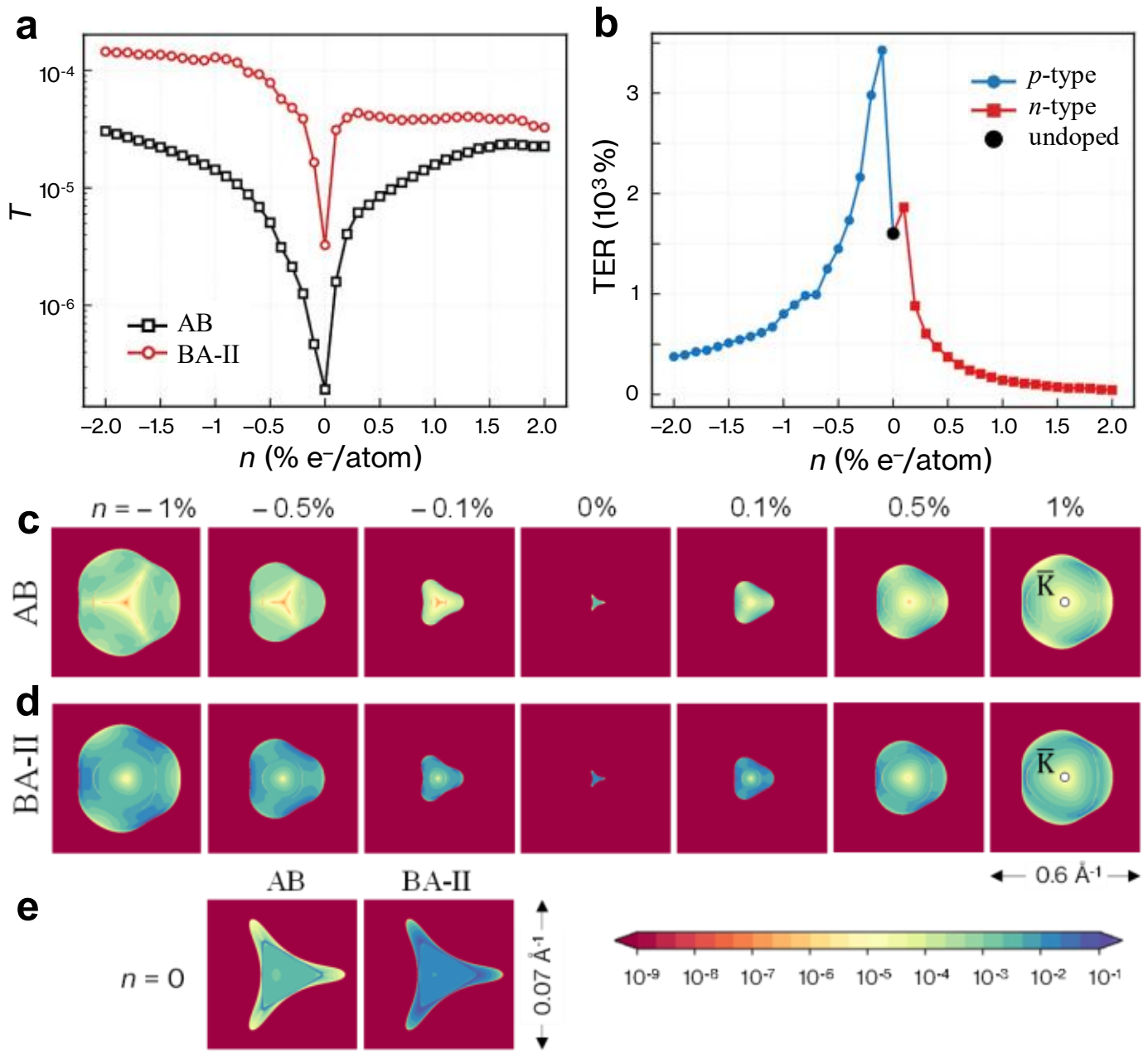

**Fig. 4 | Transmission and TER in a graphite/polar *h*-BN/graphite FTJ with polarization-controlled interface-registry. a,b,** Zero-bias transmission $T$ for AB and BA-II states (**a**) and corresponding TER (**b**) as functions of equal electrode doping, $n_L = n_R = n$. **c,d,** Momentum-resolved transmission maps for AB- (**c**) and BA-II (**d**) at the indicated doping $n$. **e,** Zoomed-in transmission maps at $n = 0$.

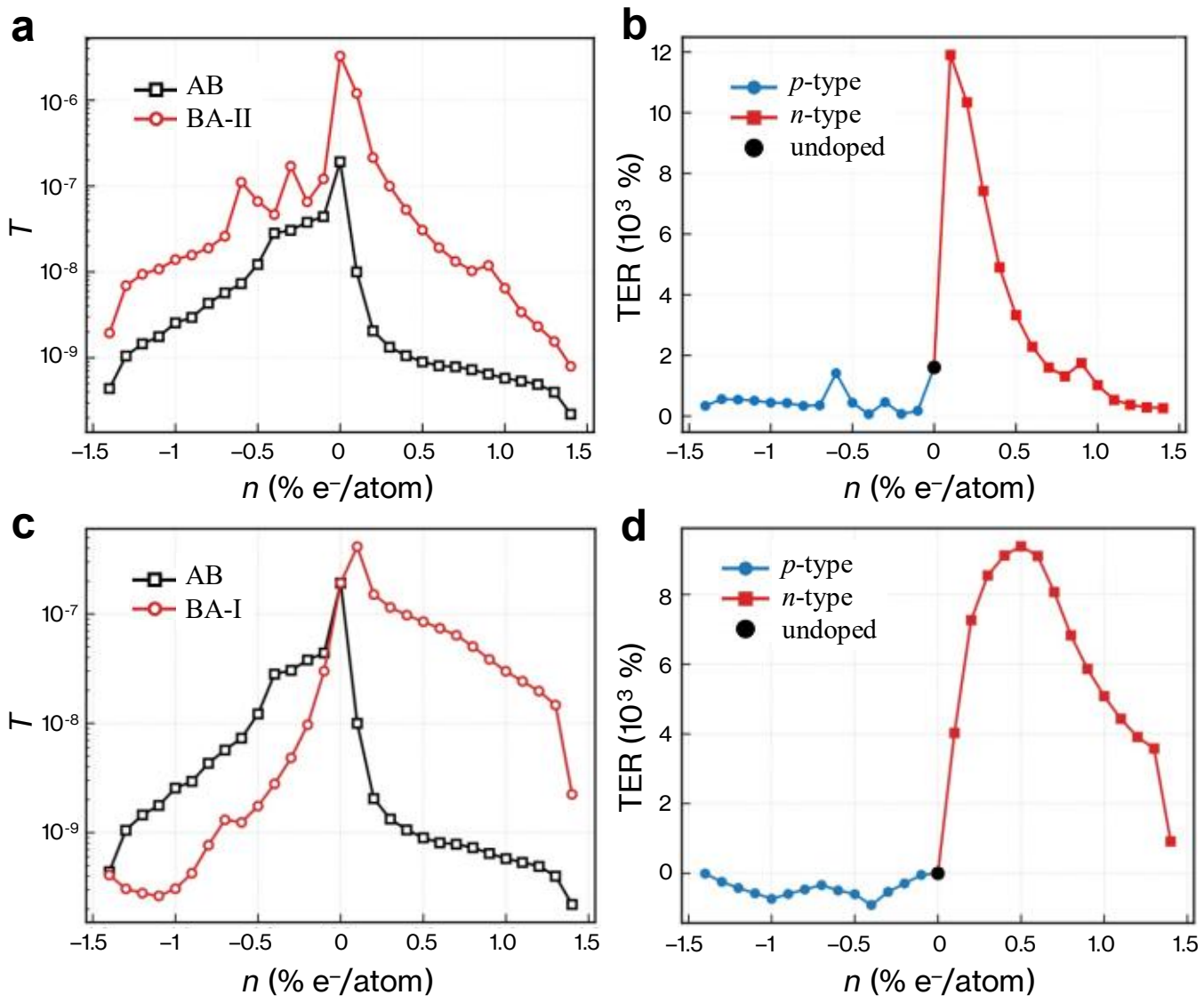

**Fig. 5 | Transmission and TER in a graphite/*h*-BN/graphite FTJ with unequal electrode doping. a,b**, Zero-bias **t**ransmission $T$ for AB and BA-II states (**a**) and corresponding TER (**b**) as functions of doping $n_L = n$ in the left electrode with $n_R = 0$. **c,d,** Corresponding transmission (**c**) and TER (**d**) for the AB and BA-I states. Doping is applied to the left electrode, $n_L = n$, while the right electrode remains undoped, $n_R = 0$. In **b,d**, blue and red curves denote hole and electron doping, respectively. Black dots indicate undoped junction ($n = 0$).

## Effect of Polarization-Controlled Interface Registry on TER

Equal doping of the two electrodes, $n_L = n_R = n$, isolates the effect of interface-registry on TER by preserving equivalent bulk electrodes and eliminating doping-induced screening asymmetry. Polarization reversal from AB to BA-II changes one electrode/barrier interface from an N-centered registry (II) to a B-centered registry (IV) (**Fig. 3a**), while the other retains registry II. This structural change yields finite TER despite identical, equally doped electrodes.

We calculate the total zero-bias transmission at $E_F$ as a function of $n$ for both configurations and define the TER ratio as $\text{TER} = \frac{T_{BA} - T_{AB}}{\min(T_{AB}, T_{BA})} \times 100\%$. This definition normalizes the transmission difference to the lower transmission and preserves its sign, with positive TER indicating a more conductive polarization-reversed state.

**Figure 4** demonstrates the appearance of sizable TER for an FTJ with identical, equally doped electrodes. The BA-II state is more transmissive than AB throughout the plotted doping range, with positive TER reaching a maximum of approximately $3.4 \times 10^3\%$ near $n = -0.1\%$. These results show that changing the atomic registry at one interface upon polarization reversal is sufficient to produce a large resistance change, without different electrode materials or unequal doping.

The higher transmission of BA-II is consistent with the proximity of $E_F$ to the *h*-BN VBM (**Figs. S3b-d**), which is dominated by N $2p_z$ orbitals [41]. Near this edge, tunneling is controlled by slowly decaying evanescent states near $K$ that connect continuously to the valence band [42]. These states therefore retain substantial N $2p_z$ character and provide tunneling channels compatible with the graphite states localized near $\overline{\text{K}}$**.** Changing one interface from registry II to registry IV replaces N atoms above C-hexagon centers with N atoms vertically aligned with C sites (**Fig. 3a**). This alignment enhances coupling between graphite C $2p_z$ orbitals and the N-derived evanescent states, providing a microscopic explanation for the higher transmission of BA-II.

Transmission in both polarization states is lowest near charge neutrality and generally increases with electron or hole doping (**Fig. 4a**) as the regions supporting propagating graphite states expand (**Fig. 2b**). At sufficiently large $|n|$, TER decreases for both types of doping (**Fig. 4b**), suggesting that the additional channels are less sensitive to interface registry. Consistent with this interpretation, the $\boldsymbol{k}_{\parallel}$-resolved transmission maps at different $n$ (**Figs. 4c-e**) show that the relative transmission contrast between AB and BA-II is strongest near charge neutrality ($n = 0, \pm 0.1\%$), where the transmission is concentrated around the $\overline{\text{K}}$ point. As $|n|$ increases, states farther from $\overline{\text{K}}$ contribute more strongly to transport, increasing transmission in both polarization states while reducing their relative contrast and hence TER. It is notable that the decrease is substantially steeper for electron doping than for hole doping (**Fig. 4b**). This asymmetry is consistent with the shift of $E_F$ relative to the *h*-BN VBM (**Figs. S3b-d**). Hole doping moves $E_F$ toward the VBM, where the N-derived tunneling states are expected to produce a stronger transmission contrast between the two interface registries, whereas electron doping moves $E_F$ away from the VBM, weakening this contrast.

Doping only the left electrode, $n_L = n$ and $n_R = 0$, introduces asymmetric polarization screening, providing an additional mechanism for TER. In contrast to equal doping, doping one electrode while leaving the other undoped generally suppresses transmission in both AB and BA-II states as $|n|$ increases (**Fig. 5a**). Although doping expands the regions supporting propagating states in the left electrode, transmission remains restricted by the small, near-neutrality pockets in the right electrode (**Fig. S4**). The reduced overlap of propagating states at conserved $\boldsymbol{k}_{\parallel}$ suppresses transmission despite the increased carrier concentration. TER remains positive throughout the plotted range. Electron doping enhances TER over the entire range considered, with a maximum of approximately $1.2 \times 10^4\%$ at modest doping, whereas hole doping reduces it (**Fig. 5b**).

To clarify the origin of these contrasting responses for electron and hole doping, we compare the AB state with the idealized BA-I state, which preserves both interface registries upon polarization reversal and isolates the effect of asymmetric electrode doping (**Figs. 5c,d**). At $n = 0$, the two structures are related by mirror symmetry and have identical total transmission. Doping only the left electrode breaks this electrode-exchanging symmetry, producing a finite transmission contrast between the polarization states. The resulting TER is negative for hole doping and positive for electron doping, reaching a maximum of approximately $9.4 \times 10^3\%$ on the electron-doped side.

The reversal of TER between electron and hole doping can be understood through the energy dependence of the *h*-BN evanescent states, following the electron- and hole-tunneling picture of Guo *et al.* [43]. In the undoped junction, $E_F$ lies approximately 1.3 eV above the *h*-BN VBM, close to the maximum of the attenuation constant $\kappa(E)$ for the K-point evanescent branch reported by Faleev *et al.* [42]. This branch is particularly relevant because the propagating graphite states are located near $\overline{\mathrm{K}}$. Shifting $E_F$ across this maximum changes the sign of $d\kappa/dE$, reversing the transmission response to polarization-induced electrostatic shifts (**Fig. S5**).

On the higher-energy side of the maximum, $d\kappa/dE < 0$, corresponding to electron-like tunneling. An upward shift of the barrier bands relative to $E_F$ lowers the carrier energy measured from the band edges, increasing attenuation and reducing transmission. On the lower-energy side, $d\kappa/dE > 0$, corresponding to hole-like tunneling, and the same upward shift instead reduces attenuation and increases transmission. Unequal electrode screening therefore produces opposite transmission contrasts in these two regimes. Assuming that undoped graphite has the longer screening length, polarization pointing from the undoped toward the doped electrode gives lower transmission in the electron-like regime and higher transmission in the hole-like regime [43]. A doping-induced crossover between these regimes thus explains the TER sign reversal in the idealized junction with preserved interfacial registries.

Additional calculations with the right electrode electron- or hole-doped to $0.5\%$ show that large TER persists, while its doping dependence changes substantially (**Fig. S6**). Compared with the junction with an undoped right electrode, the TER maximum shifts from electron doping of the left electrode toward hole doping for $n_R = 0.5\%$ and toward charge neutrality for $n_R = -0.5\%$. In both cases, TER reaches approximately $1.1 \times 10^4\%$. This giant response reflects the combined effects of interface asymmetry induced by polarization switching and the substantially different screening lengths of doped and nearly undoped electrodes.

## DISCUSSION AND CONCLUSIONS

The central result of this work is that interlayer sliding can itself generate the structural asymmetry required for TER. Even with identical, equally doped electrodes and initially equivalent interfaces, polarization reversal changes the registry at one interface and produces substantial resistance contrast. In graphite/polar bilayer *h*-BN/graphite FTJs, the preferred BA-II state replaces one N-centered interface with a B-centered interface while preserving the other, demonstrating TER driven by polarization-controlled interface registry.

Our calculations identify preferred commensurate endpoint structures without determining switching barriers or kinetics. Macroscopic switching may proceed through nucleation and motion of stacking domain walls, with the locally displaced layer and resulting interface registry influenced by pinning, strain, and twist. Different structural domains may undergo registry changes at opposite interfaces, while twisted or incommensurate junctions sample multiple local registries. Spatial averaging may reduce the macroscopic TER if local transmission changes partly compensate. Establishing the net effect requires a separate investigation of domain structures and their local transport properties.

The predicted results describe zero-bias, linear-response transport. At finite bias, the applied field modifies the polarization-dependent barrier profile. Because the symmetry relating opposite polarization states also reverses the bias, their currents can differ at the same voltage, producing TER even with identical electrodes and equivalent interfaces [13,14]. This bias-induced contribution may enhance or suppress registry-induced TER and even reverse its sign. Resolving their combined effect requires self-consistent finite-bias transport calculations.

These considerations suggest an experimental strategy for distinguishing the contributions to TER. Extrapolating low-bias conductance to zero voltage would separate a persistent linear-response contrast from bias-induced effects. Independent gating could establish equal electrode carrier densities to suppress doping-induced screening asymmetry, followed by controlled unequal doping to assess its influence. Correlating the remaining zero-bias contrast with local measurements of domain structure and interfacial registry before and after polarization reversal would directly test the proposed mechanism, provided pre-existing interface asymmetry is excluded.

Overall, our findings demonstrate that electric polarization and interfacial structure are intrinsically linked in sliding FTJs and cannot generally be treated independently. The displacement that reverses polarization can also change the registry between the barrier and electrodes, making interface energetics central to the resulting electrical response. This mechanism establishes interface registry as a key design parameter for sliding FTJs and must be taken into account when interpreting experimental resistance-switching data.

## METHODS

First-principles calculations were performed using density functional theory (DFT) with a linear combination of atomic orbitals (LCAO) basis, as implemented in QuantumATK [44]. Exchange and correlation were described by the Perdew-Burke-Ernzerhof (PBE) functional [45], supplemented by the vdW correction [46]. Bulk graphite and polar bilayer *h*-BN were sampled using $18 \times 18 \times 3$ and $18 \times 18 \times 1$ *k*-point meshes, respectively. A 15 Å vacuum region separated periodic images of the isolated *h*-BN bilayer. Structures were relaxed until the maximum residual force was below 0.001 eV/Å. The out-of-plane polarization was evaluated using the Berry-phase method [47]. All self-consistent-field (SCF) calculations were converged to a tolerance of $10^{-8}$ Hartree, using a density mesh cutoff of 150 Hartree.

Zero-bias transport properties were calculated using the DFT-nonequilibrium Green’s-function (NEGF) method [44, 48], with semi-infinite graphite electrodes along [001] and periodic boundary conditions in the transverse plane. Dirichlet boundary conditions were imposed on the electrostatic potential at the electrode boundaries. Transmission spectra and graphite propagating-channel maps were evaluated using a dense $800 \times 800$ transverse *k*-point grid to resolve features near the projected Dirac points. Electrode and device density matrices were converged to $10^{-8}$. Carrier doping was introduced using the atomic compensation charge method by rescaling the neutral atomic reference densities of carbon atoms in selected electrodes and their equivalent central-region electrode extensions according to the prescribed doping charge per atom.

## ASSOCIATED CONTENT

### Supporting Information

Supporting Information is available free of charge at [...]. It includes details of the computational methods and additional information.

### Author Contributions

E. Y. T. conceived the study and directed the project. O. T. performed the DFT calculations of the atomic and electronic structures of the FTJs and evaluated their quantum transport properties. K. H. provided technical guidance on the DFT calculations and contributed to verifying the results. All authors analyzed and discussed the results. O. T. and E. Y. T. wrote the initial draft, and all authors reviewed, edited, and approved the final manuscript.

### Acknowledgments

This work was supported by the U.S. Department of Energy, Office of Science, Basic Energy Sciences, under Award No. DE-SC0026103 and by the National Science Foundation through the University of Nebraska-Lincoln Materials Research Science and Engineering Center (MRSEC) under Award No. 2614708. Computational resources were provided by the Holland Computing Center at the University of Nebraska.

### Notes

The authors declare no competing financial interest.

## AUTHOR INFORMATION

### Corresponding Author

Evgeny Y. Tsymbal – https://orcid.org/0000-0002-6728-5480;
Email: tsymbal@unl.edu

### Authors

Omar Taha–
Email: otaha2@huskers.unl.edu
Kai Huang –
Email: khuang5@unl.edu

SUPPORTING INFORMATION

# Polarization-Controlled Interface Registry in Sliding Ferroelectric Tunnel Junctions

Omar Taha[1], Kai Huang[1], and Evgeny Y. Tsymbal[1]*

[1] *Department of Physics and Astronomy & Nebraska Center for Materials and Nanoscience, University of Nebraska, Lincoln, Nebraska 68588-0299, USA*

**Email:** tsymbal@unl.edu

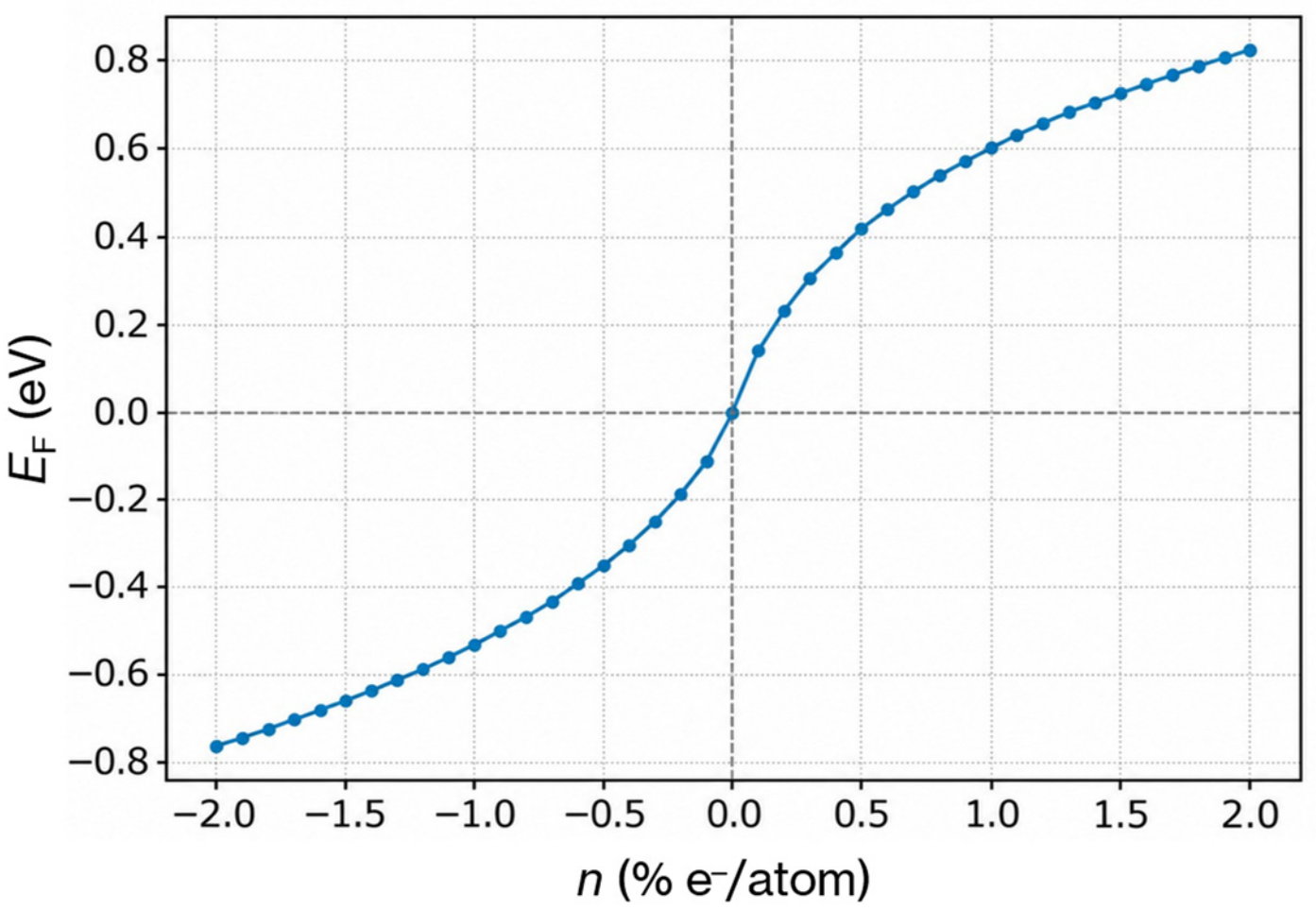

**Fig. S1 | Doping-induced Fermi-energy shift in graphite.** Calculated Fermi energy $E_F$ relative to its undoped value as a function of doping concentration $n$, expressed as a percentage of an electron per carbon atom. Positive and negative $n$ correspond to electron and hole doping, respectively.

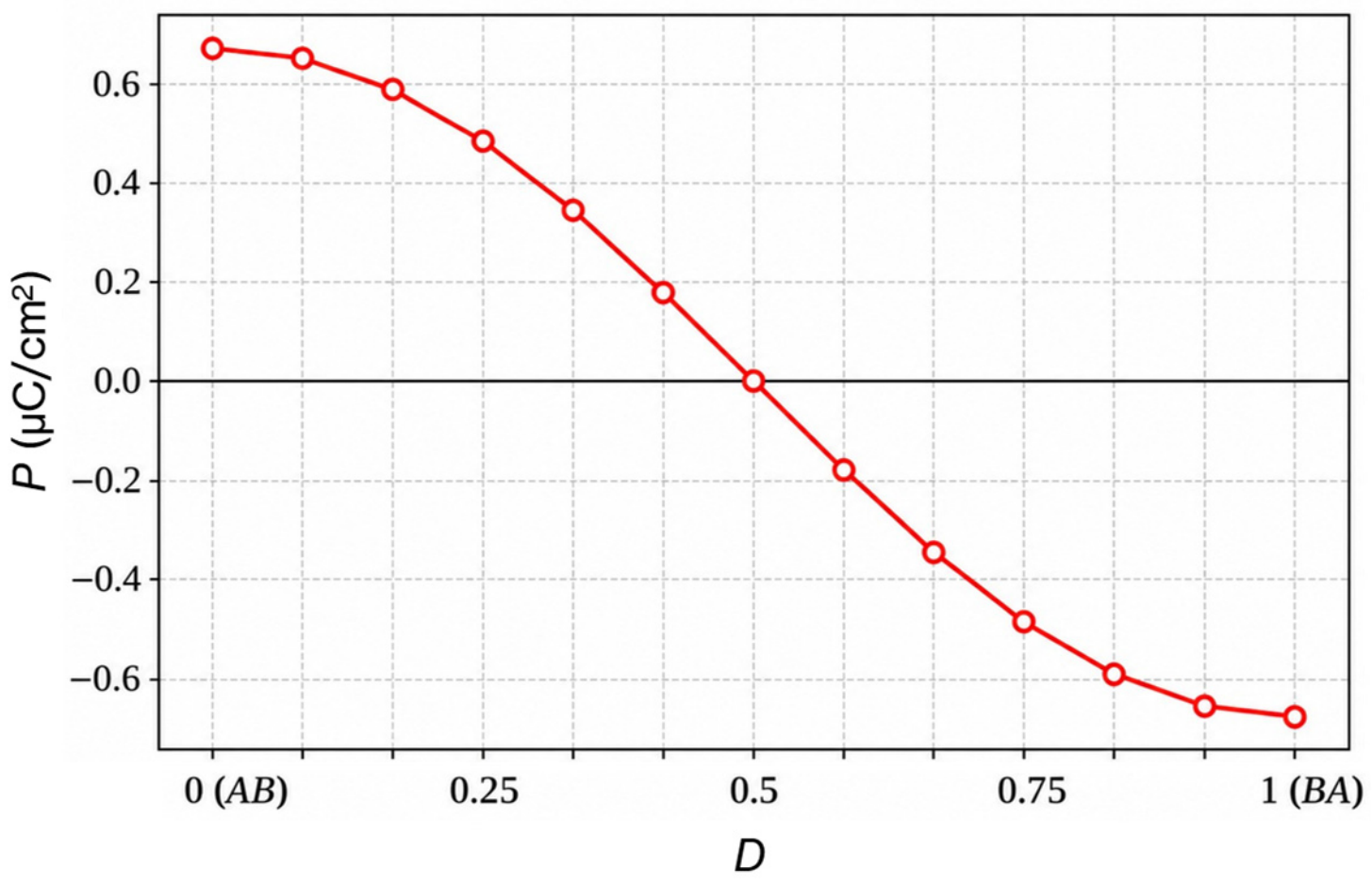

**Fig. S2 | Out-of-plane polarization $P$ of a polar $h$-BN bilayer** as a function of relative interlayer displacement $D$ along the sliding path from AB to BA stacking.

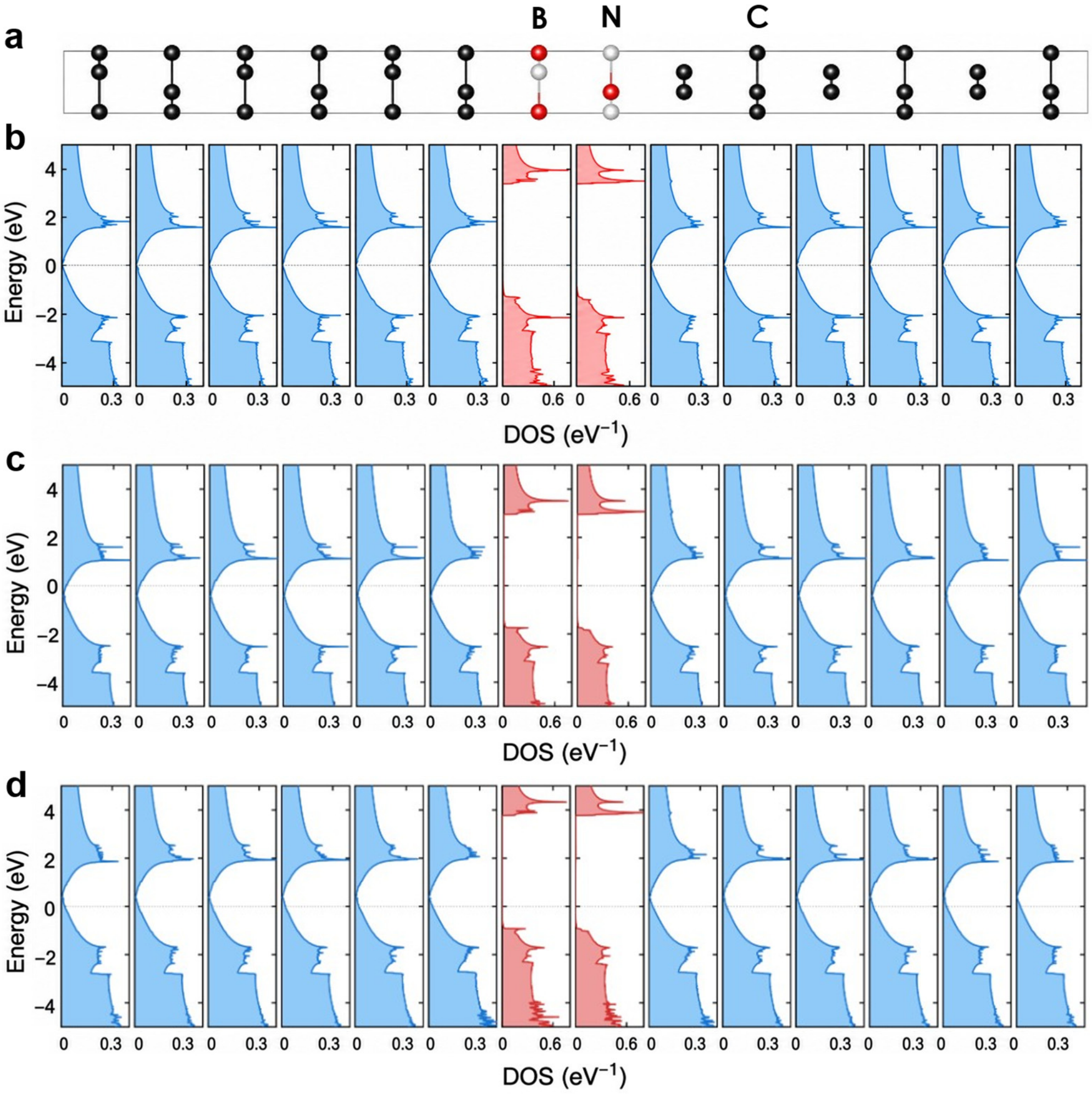

**Fig. S3 | FTJ structure and layer-resolved electronic states. a,** Atomic structure of the graphite/*h*-BN/graphite FTJ containing an AB-stacked *h*-BN bilayer and six graphene layers on each side, connected to semi-infinite graphite electrodes. **b-d,** Layer-resolved density of states (DOS) for undoped electrodes (**b**) and equally doped electrodes with $n = +0.5\%$ (**c**) and $n = -0.5\%$ (**d**). Each panel corresponds to a graphene (blue) or *h*-BN (red) monolayer. Energies are referenced to $E_F = 0$, indicated by the horizontal dashed line.

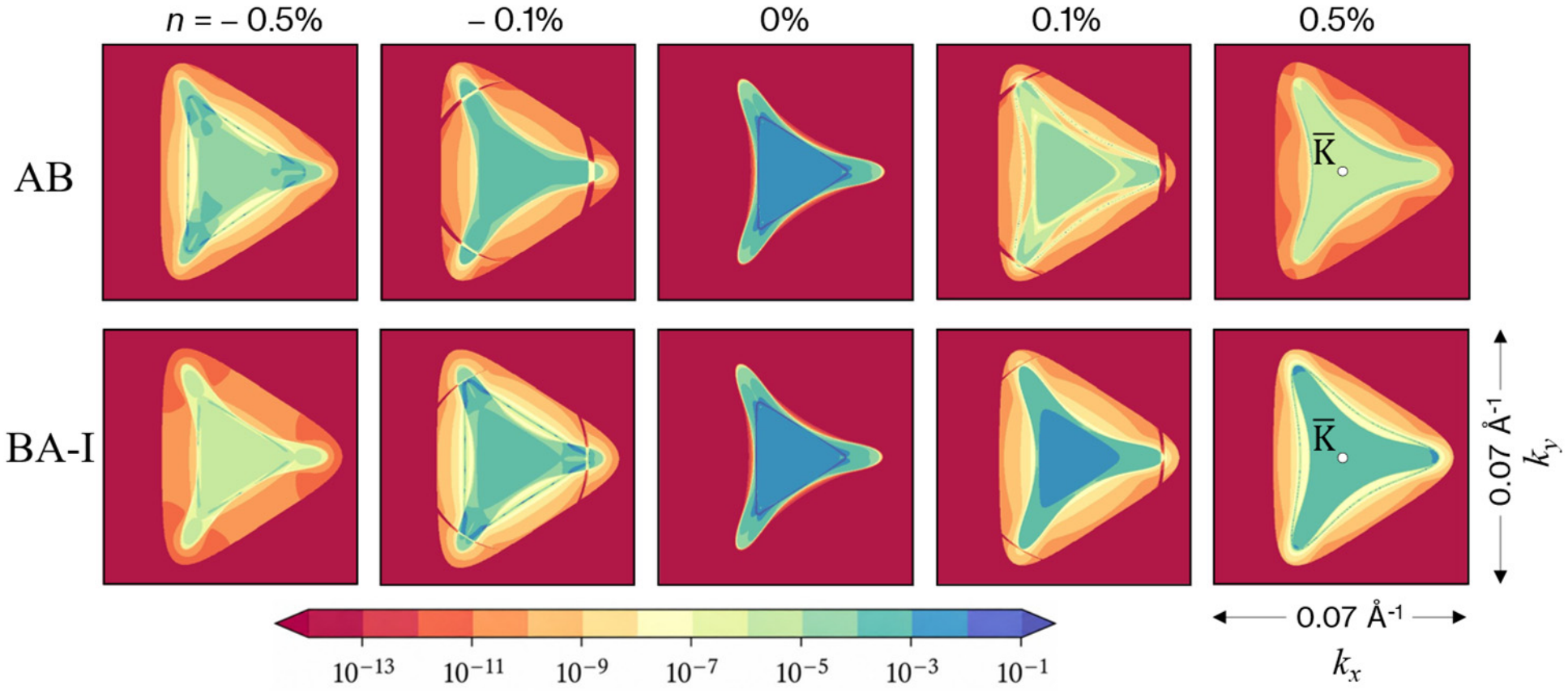

**Fig. S4 | Momentum-resolved transmission with doping applied only to the left electrode.** Zero-bias transmission $T(\boldsymbol{k}_{\parallel})$ for the AB (top row) and BA-I (bottom row) states at the indicated left-electrode doping concentrations $n_L = n$, with the right electrode being undoped, $n_R = 0$. Each map shows a region around the projected $\overline{K}$ point. The color scale is logarithmic. The horizontal and vertical extents of each map are $0.07\ Å^{-1}$.

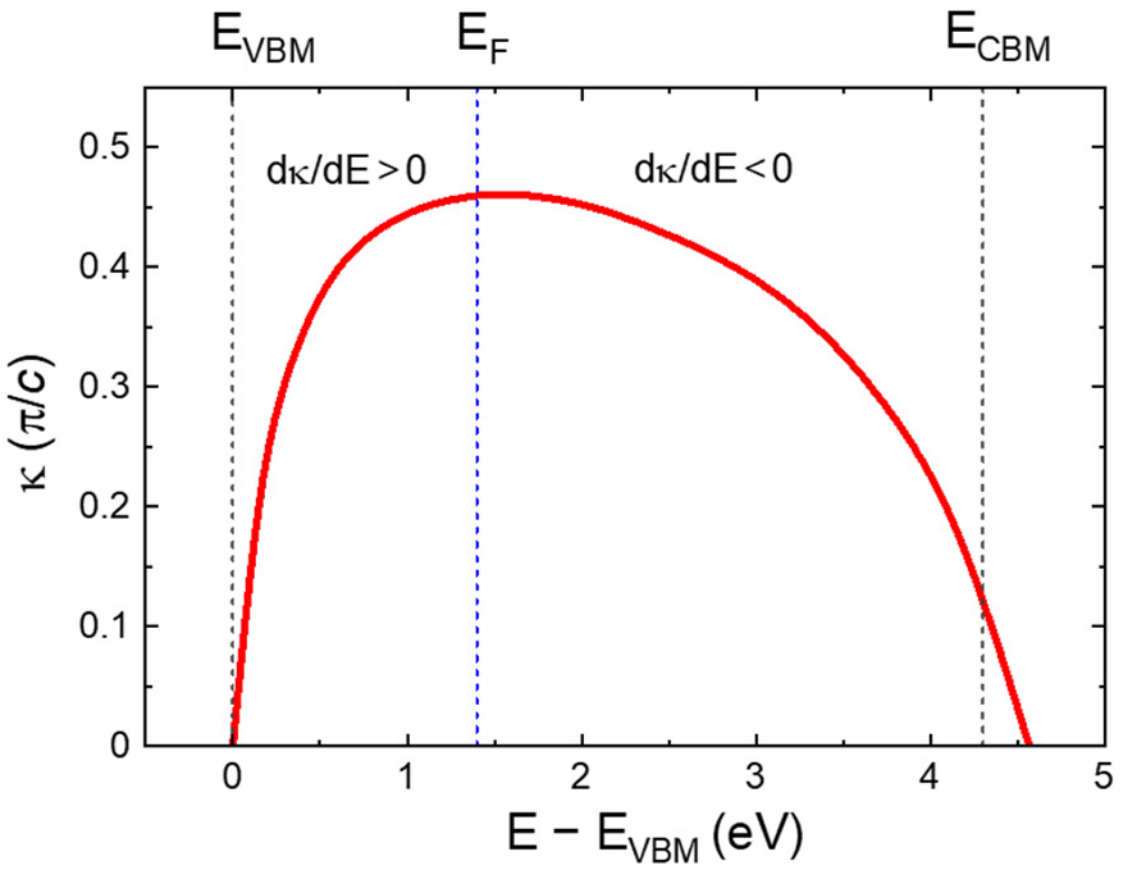

**Fig. S5 | Energy dependence of the evanescent-state decay constant in bulk *h*-BN.** The decay constant $\kappa$ at the K point as a function of energy relative to the valence-band maximum (VBM), $E - E_{VBM}$. The gray dashed lines mark the valence- and conduction-band edges, and the blue dashed line marks the Fermi level of the undoped junction. The slope is positive ($d\kappa/dE > 0$) on the lower-energy side of the maximum, corresponding to hole-like tunneling, and negative ($d\kappa/dE < 0$) on the higher-energy side, corresponding to electron-like tunneling. Adapted from Faleev, S. V. *et al.*, *Phys. Rev. B* **2015**, *92*, 235118.

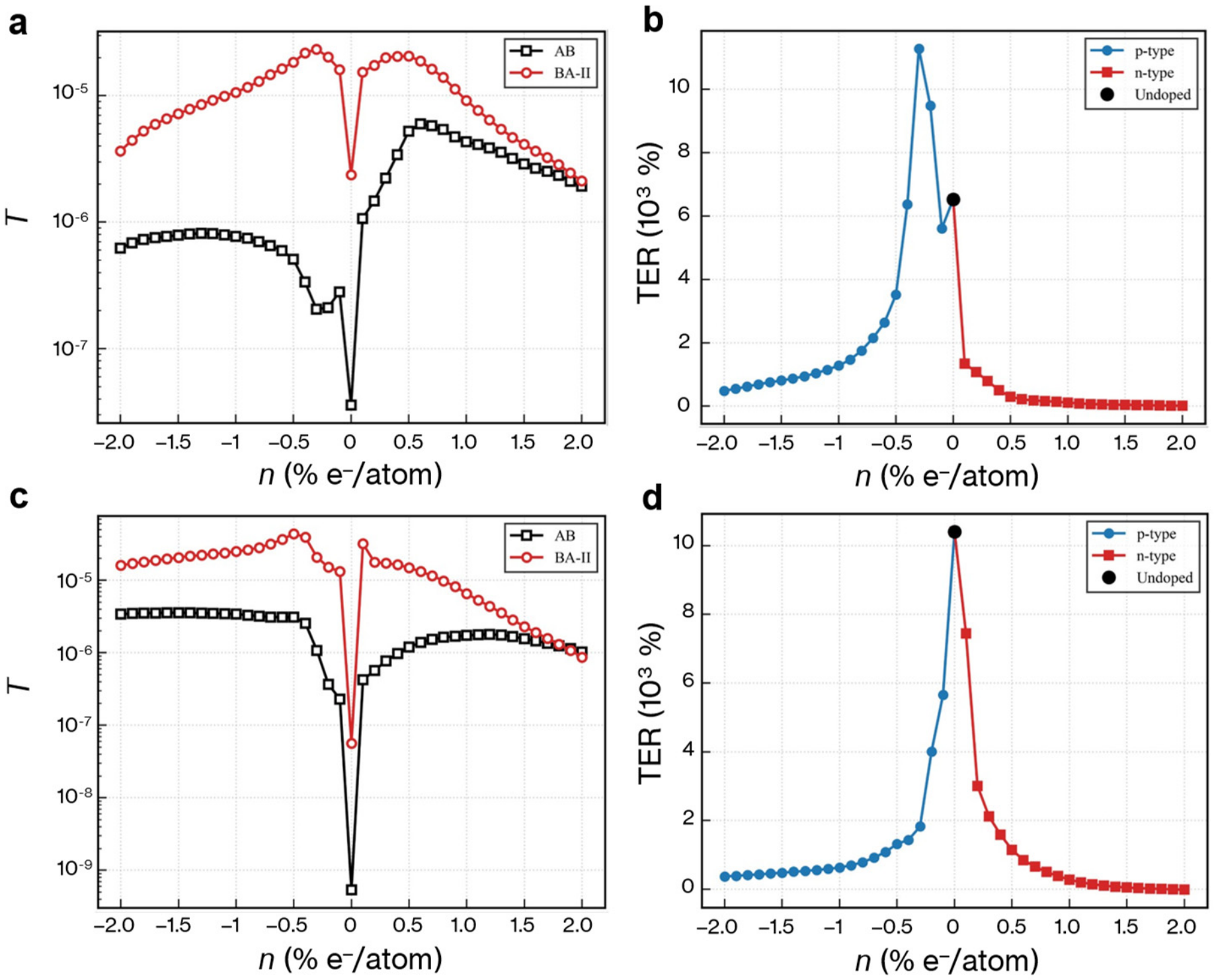

**Fig. S6 | Transmission and TER in a graphite/*h*-BN/graphite FTJ with a doped right electrode. a,b,** Zero-bias transmission (T) at the Fermi energy for the AB and BA-II states (**a**) and corresponding TER (**b**) as functions of left-electrode doping $n_L = n$, with right-electrode doping fixed at $n_R = 0.5\%$. **c,d,** Corresponding results for $n_R = -0.5\%$. In **b,d**, blue and red curves denote hole and electron doping of the left electrode, respectively. Black dots indicate $n_L = 0$.